\documentclass[11pt,a4paper]{article}

\usepackage[T1]{fontenc}
\usepackage[utf8]{inputenc}
\usepackage{lmodern}
\usepackage{microtype}
\usepackage[margin=2cm,top=2.25cm,bottom=2.25cm,headheight=12pt]{geometry}
\usepackage{multirow}

\makeatletter
\usepackage{newtxtext,helvet}
\newcommand{\keywords}[1]{\def\@keywords{#1}}
\usepackage{fancyhdr,lastpage}
\fancypagestyle{plain}{%
\lhead{}\chead{}\rhead{}
\lfoot{}%
\cfoot{}%
\rfoot{\small\sffamily\bfseries\thepage/\pageref{LastPage}}%
}

\renewcommand{\@maketitle}{%
\vskip-36pt%
{\raggedright\sffamily\bfseries\fontsize{20}{25}\selectfont \@title\par}%
\vskip10pt
{\raggedright\sffamily\fontsize{12}{16}\selectfont  \@author\par}
\vskip18pt%
}

\newenvironment{affiliations}{%
    \setcounter{enumi}{1}%
    \sffamily\fontsize{10}{12}\selectfont\setlength{\parindent}{0in}%
    \sloppy\begin{list}{\upshape$^{\arabic{enumi}}$}{%
        \usecounter{enumi}%
        \setlength{\leftmargin}{0.2 cm}%
        \setlength{\topsep}{0in}%
        \setlength{\labelsep}{0.2cm}%
        \setlength{\labelwidth}{0in}%
        \setlength{\listparindent}{0in}%
        \setlength{\itemsep}{0ex}%
        \setlength{\parsep}{0in}%
        }
    }{\end{list}\par\vspace{12pt}}
    
    \renewenvironment{abstract}{%
    \setlength{\parindent}{0in}%
    \setlength{\parskip}{0in}%
    \bfseries\sffamily\small%
    }{\par\vskip25pt}

\def\bibcommenthead{}%
\RequirePackage{authblk}
\usepackage{sectsty}
\allsectionsfont{\sffamily}
\paragraphfont{\normalfont\sffamily\normalsize\bfseries\itshape}
\subparagraphfont{\normalfont\sffamily\normalsize\itshape}
\makeatother

\usepackage[super,sort&compress]{natbib}

\usepackage[hyphens]{url}
\usepackage[colorlinks=true,allcolors=blue]{hyperref}

\usepackage{graphicx}
\usepackage{xcolor}
\usepackage[labelfont={bf,sf},labelsep=period, justification=raggedright]{caption}
\usepackage{subcaption}
\usepackage{amsmath}
\usepackage{amssymb}
\usepackage{booktabs}
\usepackage{float}

\let\OriginalUnderscore\_
\renewcommand{\_}{\OriginalUnderscore\allowbreak}
\usepackage[inline]{enumitem}
\usepackage{todonotes}
\usepackage[capitalize,noabbrev]{cleveref}
\makeatletter\def\crefrangeconjunction@preamble{--}\makeatother

\newcommand{\mail}[1]{\href{mailto:#1}{\mbox{#1}}}
\newcommand{\orcid}[1]{\href{https://orcid.org/#1}{\mbox{#1}}}

\title{A dataset of phishing and legitimate emails with human classification judgments and psychometric profiles}

\author[1,*]{Giuseppe Desolda}
\author[2]{Andrea Esposito}
\author[1]{Francesco Greco}
\author[1]{Cesare Tucci}
\affil[1]{Department of Computer Science, University of Bari Aldo Moro, Via E. Orabona 4, 70125, Bari, Italy}
\affil[2]{Wimmics team, Inria, Université Côte d’Azur, CNRS, I3S, 930 route des Colles, BP 145, Sophia Antipolis CEDEX, 06903, France}
\affil[*]{Corresponding author}

\date{}

\begin{document}

\maketitle
\begin{affiliations}
 \item[E-Mails:] \mail{giuseppe.desolda@uniba.it}, \mail{andrea.esposito@inria.fr}, \mail{francesco.greco@uniba.it}, \mail{cesare.tucci@uniba.it}
 \item[ORCIDs:] \orcid{0000-0001-9894-2116} (G.D.), \orcid{0000-0002-9536-3087} (A.E.), \orcid{0000-0003-2730-7697} (F.G.), \orcid{0000-0001-5181-7115} (C.T.)
\end{affiliations}

\begin{abstract}
This Data Descriptor documents a dataset that links simulated email messages, individual psychometric characteristics relevant to phishing susceptibility (i.e., personality traits, emotional intelligence traits, susceptibility to persuasion dimensions), and their phishing-recognition responses. In particular, this corpus contains 36 English-language emails, evenly split between phishing and legitimate messages, covering six communication topics, and three intended difficulty levels. The 143-column email matrix comprises eight experimental metadata fields (including the HTML content), four stimulus-design descriptors, 81 deterministic characteristics, 27 content and presentation cues directly coded during corpus preparation, and 23 contextual semantic descriptors for which three LLM readings per email are documented. Inter-annotator reliability is assessed separately for the 23 semantic descriptors using two recorded reviewer-rating series and their adjudicated consensus values. An online study recruited 543 participants, of whom 541 were retained after data cleaning. Participants completed demographic and psychometric questionnaires and were each shown 12 emails to classify, with a confidence rating for every judgment. The resulting 6,479 participant--email observations (one record per participant--email pair) are linked to email ground-truth labels and participant profiles through unique identifiers. The linked records support secondary analyses of classification judgments, confidence, and their associations with participant characteristics and message properties; they do not contain observed or stated clicking behavior.
\end{abstract}

\section{Background \& Summary}

Phishing uses deceptive messages to persuade recipients to disclose sensitive information, visit fraudulent websites, or take other potentially harmful actions~\cite{alkhalil2021phishing}. Automated detection can help filter suspicious emails, but it cannot intercept every message, so recipients often remain the last line of defense: they must interpret what they read and decide whether to trust, ignore, report, or act on it. Phishing is therefore not only a technical problem but also a human one~\cite{desolda2022humanfactors}, and prior research has identified a broad range of individual and contextual factors associated with susceptibility~\cite{zhuo2023sok}. Systematic reviews of this literature emphasize that recipient characteristics cannot be considered in isolation from the circumstances in which a deceptive message is encountered~\cite{desolda2022humanfactors}: together, these factors shape whether, and how, a recipient responds to a given message.

Empirical studies show that these decisions depend on both the message and the recipient \cite{desolda2022humanfactors, desolda2026morpheus}. Susceptibility varies across individuals because it is shaped by how recipients process a message: the cues they attend to, the attention they devote to it, and their habitual email behaviors~\cite{vishwanath2011phished}. On the message side, authentic-looking design elements and persuasive techniques increase the perceived trustworthiness of an email~\cite{williams2019persuasive}. 

How difficult a phishing email is to recognize also depends on the suspicious cues visible in the message and on the context in which it is received. The NIST Phish Scale~\cite{steves2020phishscale} captures both: it considers the observable phishing cues in a message and the alignment between the message premise and its intended audience. Neither dimension is captured by a phishing/legitimate label alone. Recording cue-based characteristics alongside participant judgments therefore makes it possible to compare responses to messages that differ in their observable properties.
Together, these findings indicate that susceptibility cannot be explained by recipient traits or message properties alone, and point to three related but distinct sets of variables: participant attributes, message characteristics, and responses. MORPHEUS~\cite{desolda2026morpheus}---a multidimensional framework that organizes 50 human factors and their interrelationships and links them to established measurement instruments---offers a conceptual basis for documenting them separately. Although it addresses cybersecurity more broadly rather than phishing alone, its structure suits a dataset that must keep these components both connected and distinguishable.

Understanding the relationship between recipient characteristics, message properties, and phishing recognition also has practical implications for the design of mitigation strategies. Recent work has evaluated AI-generated phishing awareness training, finding that psychometric personalization did not provide a measurable advantage over generic training content~\cite{Greco2026Improving}. Similarly, LLM-generated explanations for phishing warnings have been investigated, showing that their effectiveness varied according to the explanatory style, message legitimacy, and individual or contextual factors~\cite{Cau2025Can,Buono2023}.

Reusable datasets are well placed to bring these strands of research together, yet existing resources cover them only in part. Phishing corpora typically document message content, technical metadata, or social-engineering characteristics. SpaPhish, for example, is a Spanish-language collection of phishing and legitimate emails with technical features and human-annotated persuasion indicators~\cite{bustio2026spaphish}, and releasing its annotation scheme helps researchers interpret these features consistently. Message-level annotations, however, describe only one side of the problem: they cannot show how different recipients interpret and respond to the same content. Pairing annotated emails with participant characteristics and individual responses connects the properties of potentially deceptive messages to the human judgments they elicit, so that the three sets of variables identified above can be analyzed together.
This pairing is most informative because susceptibility varies both between individuals and across the messages encountered by the same individual~\cite{vishwanath2011phished,williams2019persuasive,steves2020phishscale,zhuo2023sok,sheng2010phish}. A dataset in which multiple participants evaluate the same emails, and each participant evaluates multiple emails, allows both sources of variability to be studied jointly: it might support, for example, analyses of the associations between message characteristics and responses that account for differences between participants, or it might enable the investigation of interactions between recipient profiles and message features, such as whether particular characteristics of deceptive emails make recognition harder for particular groups of recipients. Releasing such a resource with documented stimuli also allows these questions to be tested on shared material, so that findings can be compared and reproduced across studies.

To overcome the limitations of the existing datasets, in this study we release a dataset that links simulated email stimuli, their annotations, participant characteristics, and individual email judgments. Specifically, the corpus contains 36 English-language emails, 18 phishing and 18 legitimate, spanning six communication topics and three intended difficulty levels assigned at design time with a cue-based adaptation of the first component of the NIST Phish Scale. Each email is described by 143 fields: eight metadata fields (including the HTML content), four labels established as design constraints, 81 deterministic features computed by a Python pipeline, 27 content and presentation cues directly coded during corpus preparation, and 23 semantic descriptors with documented LLM-assisted proposals. The inter-annotator assessment described here concerns only the 23 semantic descriptors.
Participant data were collected in an online study on Prolific, in which 541 of the 543 recruited individuals were retained after data cleaning. Participants reported demographic and Internet-use information, completed standardized questionnaires on personality, susceptibility to persuasion, and trait emotional intelligence, and then completed 12 recorded email-classification trials each, indicating whether the displayed message was phishing or legitimate and rating their confidence. The dataset comprises three linked tables: 36 email records, 541 participant records, and 6,479 participant--email response records. This structure supports analyses of variation between participants and between messages, including associations with annotated email properties; it does not include observed or stated clicking behavior.


\section{Methods}\label{sec:methods}

The dataset was produced in three phases. First, we constructed a controlled corpus of simulated phishing and legitimate emails, establishing the stimulus-design descriptors and directly coding content and presentation cues. Second, we ran an online study in which participants recruited through Prolific completed demographic and psychometric questionnaires and classified a sample of the emails. Third, after data collection, we cleaned and linked the participant and response records, computed deterministic email characteristics and participant classification-performance measures, and finalized the LLM-assisted human review of the contextual semantic descriptors. The previously established stimulus metadata, design descriptors, and directly coded cues were retained from the study source rather than computed retrospectively by the released pipeline.

\subsection{Step 1 - Email corpus construction}

\begin{figure}[p]
    \centering
    \begin{subfigure}{0.85\linewidth}
        \centering
        \includegraphics[width=0.95\linewidth]{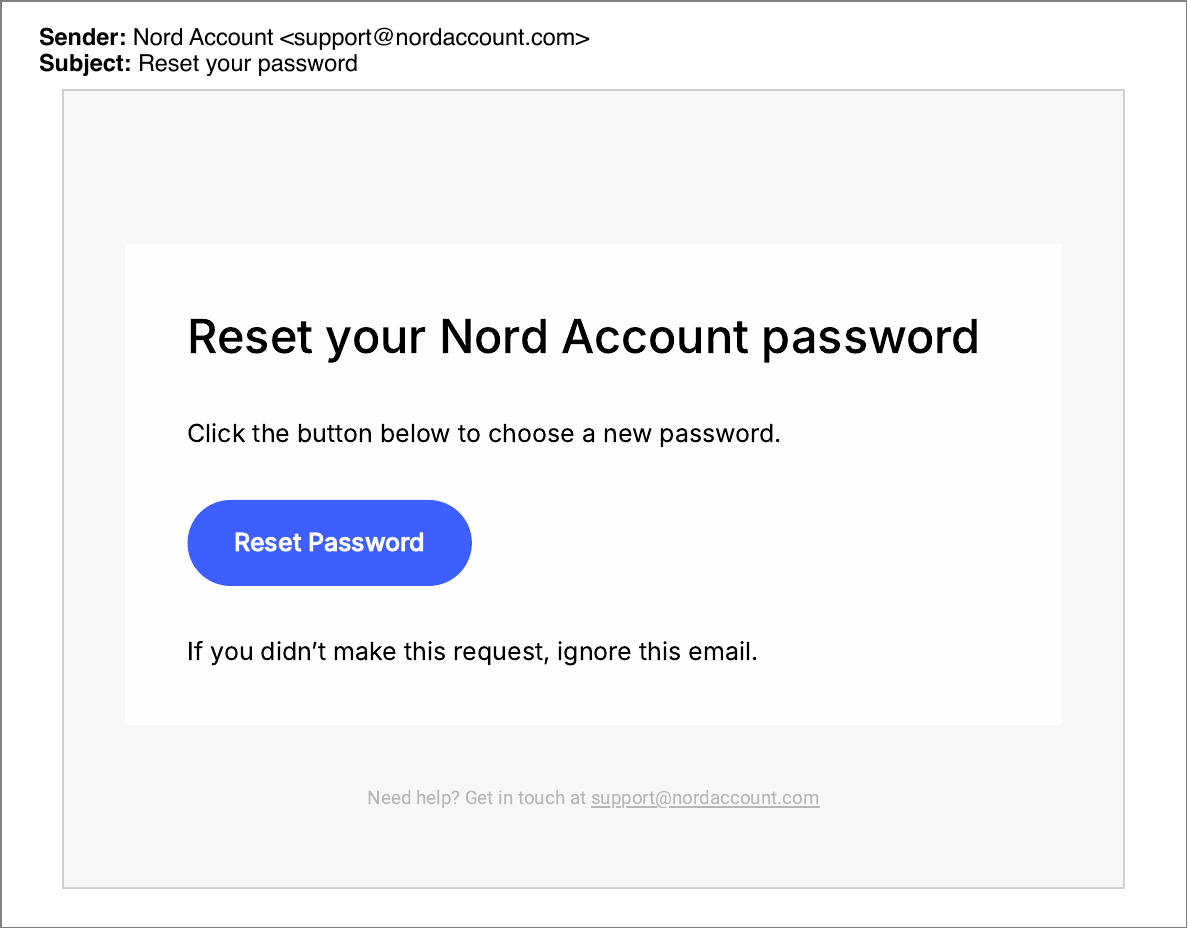}
        \caption{Legitimate email}
    \end{subfigure}
    \vspace{0.5em}
    \begin{subfigure}{0.85\linewidth}
        \centering
        \includegraphics[width=0.95\linewidth]{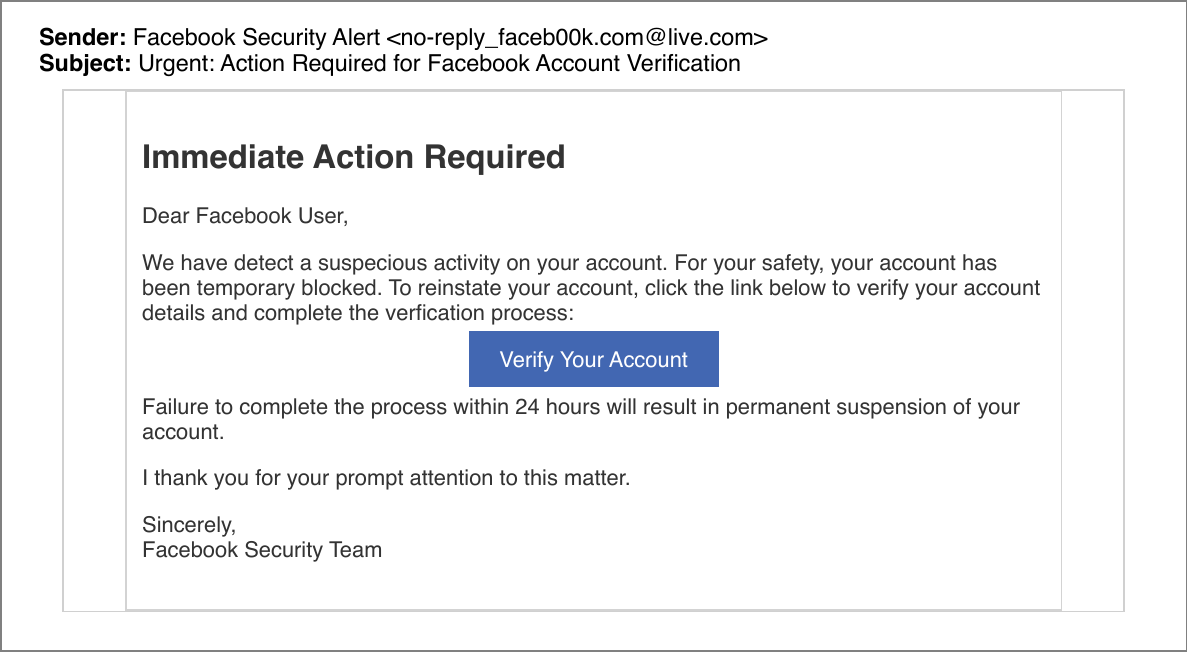}
        \caption{Phishing email}
    \end{subfigure}
    \caption{Examples of email stimuli in the corpus: (a) a legitimate message and (b) a phishing message.}\label{fig:email_examples}
\end{figure}

The email corpus was specifically designed to support the systematic collection of participant responses to phishing and legitimate email stimuli. Rather than relying on a collection of real-world emails, we adopted a controlled stimulus-construction approach to ensure a balanced representation of the message characteristics relevant to the study. This choice allowed us to control the composition of the email sets assigned to participants, particularly with respect to message class, communication topic, and intended classification difficulty. To this end, we manually designed a corpus of 36 simulated emails, evenly divided between phishing ($n = 18$) and legitimate ($n = 18$) messages. The emails were created through a hybrid approach: we first selected a base set of messages as a starting point, and we then customized each of them ad hoc so that the corpus satisfied our diversification criteria. These criteria concern aspects that the literature identifies as relevant to how users respond to emails, including classification difficulty and communication topic~\cite{Anti-PhishingWorkingGroup2024Phishing,IBM2025Cost, desolda2026morpheus}. 
During corpus preparation, we also directly coded 27 content and presentation cues, including sender-related characteristics, language and branding cues, requests for information, and persuasive elements. Unlike the categorical descriptors explicitly defined as stimulus-design constraints, these cues were not necessarily manipulated or balanced across the messages. Instead, they were identified or counted through direct inspection of the email content and presentation, without dedicated computational feature extraction or LLM-assisted annotation. Some cues involved straightforward qualitative judgments, which were recorded as part of corpus preparation. \Cref{fig:email_examples} illustrates two representative messages from the corpus.

To select the communication topics, we considered phishing trends described in the APWG Phishing Activity Trends Report 
\cite{Anti-PhishingWorkingGroup2024Phishing} and the IBM Cost of a Data Breach Report\cite{IBM2025Cost}.
Based on these reports, we selected six topics:
\begin{enumerate*}[label={(\roman*)}]
  \item suspicious activity,
  \item payment required,
  \item failed login attempts,
  \item gift card,
  \item action required, and
  \item tracking information.
\end{enumerate*}
The corpus was balanced by message class and communication topic, with three phishing and three legitimate messages for each of the six topics.

The messages used familiar commercial communication contexts associated with services commonly known to a Western European audience (e.g., Facebook and Amazon), reflecting the participants' recruitment area constraint employed in the user study. The corpus was designed to include both paired and unpaired stimuli: 24 emails were organized into 12 pairs, each comprising one phishing and one legitimate message representing a corresponding communication scenario. These pairs allow researchers to identify related messages across the two classes without assuming that their textual or visual characteristics are identical. The remaining 12 emails have no counterpart in the opposite class.

\begin{figure}[t]
\centering
  \includegraphics[width=0.5\linewidth]{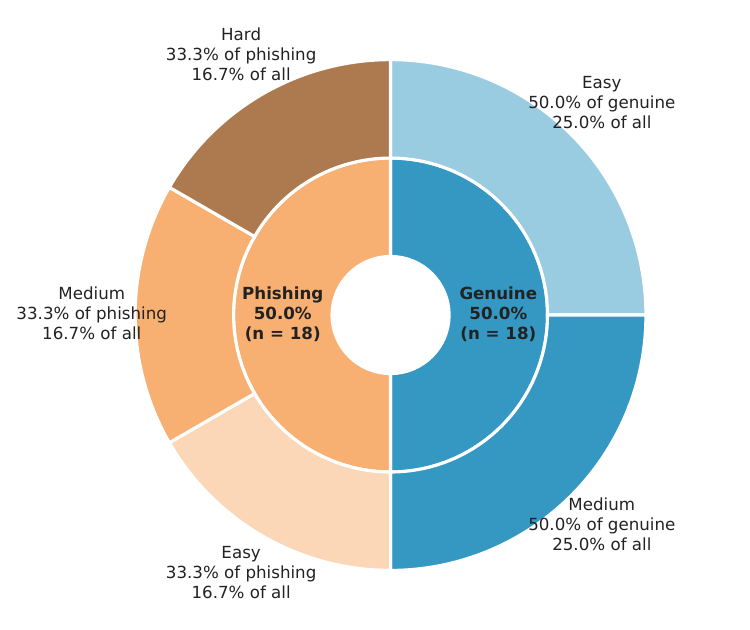}
  \caption{Distribution of intended email difficulty levels.}\label{fig:difficulty-distribution}
\end{figure}

Each email carries an intended difficulty label (\texttt{easy}, \texttt{medium}, or \texttt{hard}), assigned at design time using the suspicious-cue component of the NIST Phish Scale~\cite{steves2020phishscale,Dawkins2023NISTPhish}; its premise-alignment component is not applied. Messages were grouped by their number of suspicious cues into \emph{few} (0--8), \emph{some} (9--14), and \emph{many} (15 or more), with opposite interpretations for the two classes: fewer cues make a phishing email harder to recognize, whereas more suspicious-looking cues make a legitimate email more likely to be misclassified as phishing (see \Cref{tab:difficulties_NIST}). The released labels comprise six \texttt{easy}, six \texttt{medium}, and six \texttt{hard} phishing emails, and nine \texttt{easy} and nine \texttt{medium} legitimate emails (\cref{fig:difficulty-distribution}).
The original NIST Phish Scale evaluates the difficulty of detecting phishing messages, not the difficulty of classifying legitimate messages. Under our cue-based operationalization, the \texttt{hard} category is therefore used only for phishing stimuli, while legitimate stimuli are assigned \texttt{easy} or \texttt{medium} according to the extent to which suspicious-looking cues could lead to a false-positive judgment. These labels for legitimate messages are study-specific extensions rather than formal NIST Phish Scale ratings. It must also be noted that these labels reflect design assumptions, not empirical or independently validated estimates of difficulty. The pipeline does not recompute them from cue counts, and the per-email counts are not part of the released package. The email corpus has also been used in a previous study~\cite{Greco2026Improving}.

\begin{table}[ht]
    \centering
    \begin{tabular}{rcc}
        \toprule
         & Phishing & Legitimate  \\
        \midrule
         \texttt{easy} & \emph{many} cues & \emph{few} \\
         \texttt{medium} & \emph{some} cues & \emph{some} \\
         \texttt{hard} & \emph{few} cues & N/A \\
         \bottomrule
    \end{tabular}
    \caption{Criteria for deciding the email difficulty according to the cues of the NIST Phish Scale~\cite{Dawkins2023NISTPhish}. }
    \label{tab:difficulties_NIST}
\end{table}

\subsection{Step 2 -- Participant profiling and email classification}

\begin{figure}[p]
    \centering
    \begin{subfigure}[t]{0.48\linewidth}
        \centering
        \includegraphics[width=\linewidth]{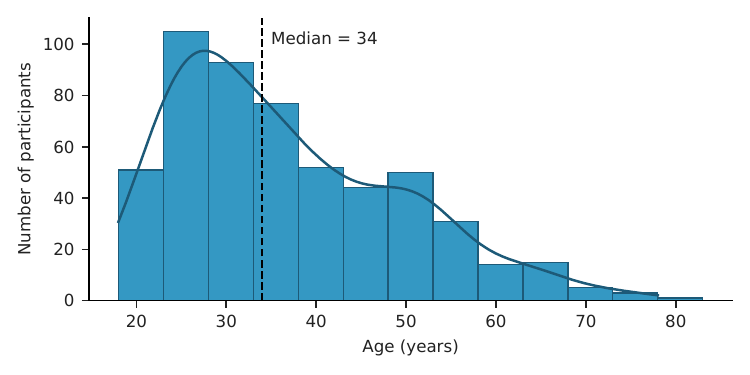}
        \caption{Age (years).}\label{fig:participants_age}
    \end{subfigure}\hfill
    \begin{subfigure}[t]{0.48\linewidth}
        \centering
        \includegraphics[width=\linewidth]{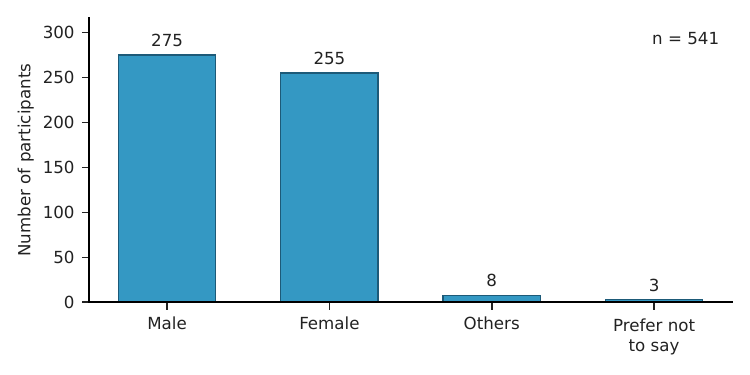}
        \caption{Self-reported gender.}\label{fig:participants_gender}
    \end{subfigure}

    \vspace{0.8em}
    \begin{subfigure}[t]{0.48\linewidth}
        \centering
        \includegraphics[width=\linewidth]{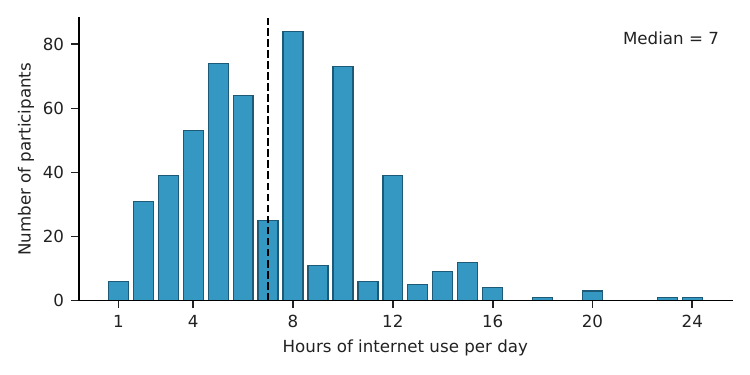}
        \caption{Estimated daily Internet use (hours).}\label{fig:participants_internet}
    \end{subfigure}\hfill
    \begin{subfigure}[t]{0.48\linewidth}
        \centering
        \includegraphics[width=\linewidth]{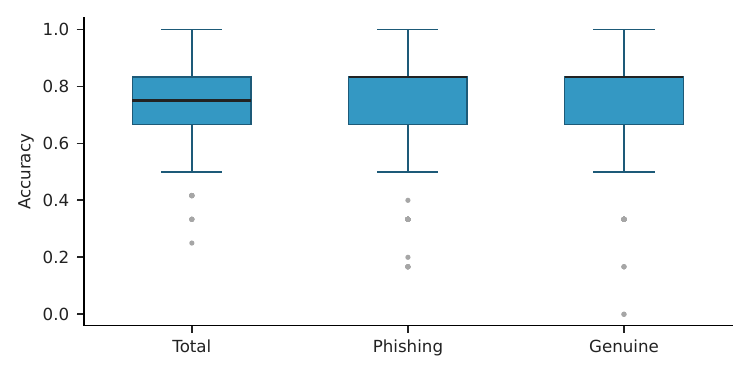}
        \caption{Classification accuracy per participant.}\label{fig:participants_accuracy}
    \end{subfigure}

    \vspace{0.8em}
    \begin{subfigure}[t]{0.48\linewidth}
        \centering
        \includegraphics[width=\linewidth]{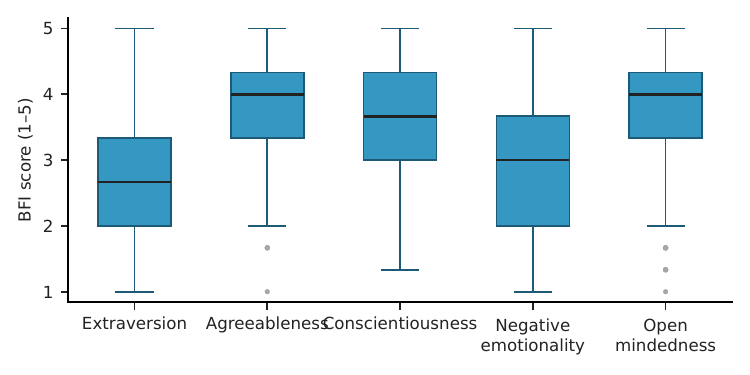}
        \caption{Big Five personality dimensions (BFI-2-XS, 1--5).}\label{fig:participants_bfi}
    \end{subfigure}\hfill
    \begin{subfigure}[t]{0.48\linewidth}
        \centering
        \includegraphics[width=\linewidth]{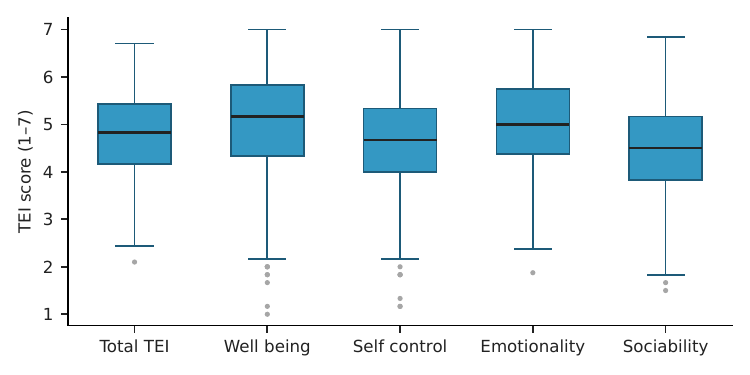}
        \caption{Trait emotional intelligence (TEIQue-SF, 1--7).}\label{fig:participants_tei}
    \end{subfigure}

    \vspace{0.8em}
    \begin{subfigure}[t]{\linewidth}
        \centering
        \includegraphics[width=\linewidth]{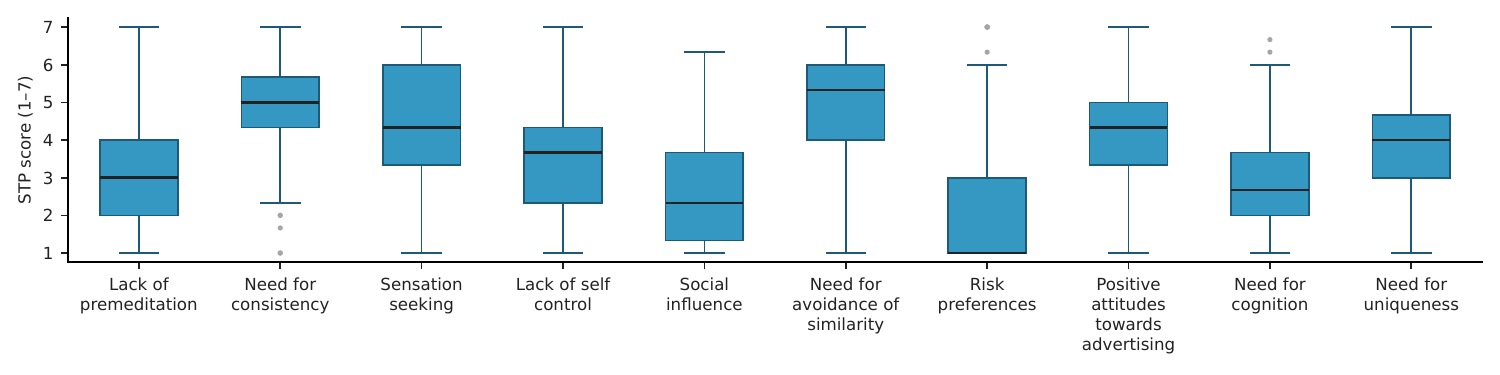}
        \caption{Susceptibility to persuasion dimensions (StP-II-B, 1--7).}\label{fig:participants_stp}
    \end{subfigure}
    \caption{Overview of the characteristics of the 541 participants included in the released dataset. (a)--(c) Demographic and Internet-use characteristics; (d) distribution of the participants' overall, phishing, and legitimate classification accuracy; (e)--(g) distributions of the psychometric dimension scores, each on the response scale of the corresponding instrument.}\label{fig:participants_overview}
\end{figure}

A total of 543 participants were recruited through Prolific (\url{https://www.prolific.com/}). Participants were required to be at least 18 years old, fluent in English, and to be from Western European countries (to be familiar with the sender names used in the emails). After accepting the study task, they were redirected to a dedicated web platform. The demographic, Internet-use, and psychometric characteristics of the retained participants are summarized in \cref{fig:participants_overview}.
All participants provided informed consent before taking part in the study: before beginning the experimental procedure, participants were presented with an electronic information sheet describing the research objectives, study activities, voluntary nature of participation, data handling procedures, potential risks, and expected benefits. Only individuals who explicitly provided digital consent were allowed to proceed. The consent also covered the sharing of de-identified study data for scientific research and reuse. Participants received a reward of £9 per hour; the task lasted around 25 minutes.
Participant information and responses were stored on university servers and de-identified for the released analytical tables. 
The management and release of participant-level data also raise privacy considerations, particularly when psychometric profiles and individual responses are made available for secondary research. More broadly, privacy-by-design approaches provide guidance for incorporating data protection requirements into human-centered software development \cite{Saltarella01092024}.
A pseudonymous study identifier links psychometric characteristics with email evaluations without including direct personal identifiers in the released records.

The study was reviewed and approved by the Research Ethics Committee of the University of Bari Aldo Moro (reference number: 2025-UNBACLE-0097019|2025-03-26).




\subsubsection{Study procedure}

After giving consent, participants completed the study on a dedicated web platform built with Laravel 9 (hosted on a server provided by the authors' institution), which presented the study information, administered the questionnaires, displayed the email stimuli, and recorded the responses. The study had two consecutive phases: a profiling questionnaire, followed by an email classification task. Every evaluation was stored with its participant and email identifiers, preserving the links between the data components. Once participants had completed the task, Prolific paid them for their participation.

\paragraph{Participant profiling}
Before evaluating the emails, participants completed a profiling questionnaire in English designed to capture individual characteristics potentially relevant to phishing-related judgments. It comprised demographic and Internet-use questions and three standardized psychometric instruments.

Participants reported their age in years (18--78 in the retained sample), their gender (male, female, others, or prefer not to say), and the number of hours per day they typically spend on the Internet (between 1 and 24). Each participant is represented in the released files by a pseudonymous study identifier. No direct personal identifiers are included in the released analytical tables.

Personality was measured with the 15-item Big Five Inventory--2 Extra-Short Form (BFI-2-XS)~\cite{soto2017bfi2s}, which yields scores for extraversion, agreeableness, conscientiousness, negative emotionality, and open-mindedness. Susceptibility to persuasion was measured with the 30-item Susceptibility-to-Persuasion II questionnaire (StP-II-B)~\cite{modic2018Persuasion}, which yields ten dimensions: lack of premeditation, need for consistency, sensation seeking, lack of self-control, social influence, need for avoidance of similarity, risk preferences, positive attitudes towards advertising, need for cognition, and need for uniqueness. Trait emotional intelligence was measured with the 30-item Trait Emotional Intelligence Questionnaire--Short Form (TEIQue-SF)~\cite{Petrides2009TEIQue}, which yields a global score and four factors: well-being, self-control, emotionality, and sociability.

To ensure data quality and comply with Prolific's policies regarding careless participants, we embedded attention checks across all three psychometric questionnaires, consisting of three instructed-response items (e.g., ``Select 4 as an answer to this question'') as well as response-time monitoring (i.e., flagging excessively rapid clicks). Participants who failed more than one attention check were automatically excluded from the study and replaced through re-recruitment on Prolific.

\paragraph{Email sampling and classification procedure}
\label{subsec:email_classification}
After profiling, each participant completed 12 recorded email-classification trials using stimuli drawn from the corpus of 36 emails. Assignment followed a stratified random-sampling procedure intended to provide six phishing and six legitimate messages covering all six communication topics, with each stimulus intended to appear no more than once per participant, covering all available difficulties, and shown in randomized order. Each email was shown as it would appear in a mail client, with sender and subject visible. For each email, participants classified the message as phishing or legitimate and rated their confidence in that classification on a scale from 1 to 7. Each classification can be compared with the ground-truth label assigned at corpus construction. 
To prevent participants from rushing through the classification task, a timer enforced a minimum inspection period for each of the 12 emails.

\subsection{Step 3 -- Post-processing}

Following data collection, the records were processed and organized into three interconnected data components:
\begin{enumerate*}[label={(\roman*)}]
  \item email-level records containing stimulus metadata, imported source annotations, and extracted features;
  \item participant-level records containing demographic, Internet-use, and psychometric information; and
  \item participant--email response records documenting individual evaluations.
\end{enumerate*}

\subsubsection{Data cleaning}\label{subsec:data_cleaning}

Data cleaning focused on identifying incomplete records and repeated measurements. Of the 543 initially recruited participants, two were excluded because their records contained incomplete or repeated measurements. The exported response table of the retained participants contains 541 participants and 6,492 response records, with 12 exported records per participant.

Additional integrity checks were performed to verify the consistency of the relationships between dataset components. Referential integrity checks found that all user responses and email identifiers match the corresponding participant and stimulus files. 
A separate key-integrity check identified nine participant--email pairs that were recorded more than once, with 13 additional records beyond the 6,479 unique participant--email pairs. Within each repeated pair, the records are identical except for their record identifier. The pipeline keeps the earliest record of each pair (the lowest identifier) and removes the other 13, so the released response table has 6,479 records, one for each participant–email pair. As a consequence, nine participants have fewer than 12 records in the released table (four have 10 and five have 11).

\subsubsection{Participant scores and classification-performance computation}\label{subsec:participant_features}

The source participant table contains the item-level responses to the three questionnaires, and the released DVC pipeline computes the 20 scores from them: five BFI-2-XS dimensions, ten StP-II-B dimensions, and five TEIQue-SF scores (four factors and a global score). Following the criteria in Table~\ref{tab:questionnaire-scoring}, the reverse items are inverted on the response scale of their instrument, and each score is the arithmetic mean of its items. The scores are expressed on the response scale of each instrument (1--5 for BFI-2-XS and 1--7 for StP-II-B and TEIQue-SF), and the item-level responses are not part of the released participant table.
Separately, the pipeline computes five participant-level classification-performance measures from each participant's records in the cleaned response table (one record per participant--email pair): overall accuracy, phishing classification accuracy, legitimate classification accuracy, phishing precision, and phishing recall.




\begin{table}[htbp]
  \centering
  \caption{Scoring formulae for the psychometric questionnaires (BFI-2-XS~\cite{soto2017bfi2s}, StP-II-B~\cite{modic2018Persuasion}, TEIQue-SF~\cite{Petrides2009TEIQue}), starting from the item-level responses (indicated as $i_x$). Reverse items must be inverted on their respective Likert scales prior to averaging.}
  \label{tab:questionnaire-scoring}
    \begin{tabular}{@{}p{0.23\linewidth}p{0.3\linewidth}p{0.40\linewidth}}
    \toprule
      \textbf{Questionnaire} & \textbf{Score} & \textbf{Formula} \\
      \midrule
      \multirow{5}{=}{\raggedright\textbf{BFI-2-XS} \\ \footnotesize{(1--5 range)} \\ \footnotesize{\textit{Reverse items:}} $i_1, i_3, i_7, i_8, i_{10}, i_{14}$} 
        & Extraversion & $\dfrac{i_1 + i_6 + i_{11}}{3}$ \\[8pt]
        & Agreeableness & $\dfrac{i_2 + i_7 + i_{12}}{3}$ \\[8pt]
        & Conscientiousness & $\dfrac{i_3 + i_8 + i_{13}}{3}$ \\[8pt]
        & Negative Emotionality & $\dfrac{i_4 + i_9 + i_{14}}{3}$ \\[8pt]
        & Open-Mindedness & $\dfrac{i_5 + i_{10} + i_{15}}{3}$ \\
      \midrule
      \multirow{10}{=}{\raggedright\textbf{StP-II-B} \\ \footnotesize{(1--7 range)} \\ \footnotesize{\textit{Reverse items:}} $i_{16}, i_{17}, i_{18}$} 
        & Lack of Premeditation & $\dfrac{i_1 + i_2 + i_3}{3}$ \\[8pt]
        & Need for Consistency & $\dfrac{i_4 + i_5 + i_6}{3}$ \\[8pt]
        & Sensation Seeking & $\dfrac{i_7 + i_8 + i_9}{3}$ \\[8pt]
        & Lack of Self-Control & $\dfrac{i_{10} + i_{11} + i_{12}}{3}$ \\[8pt]
        & Social Influence & $\dfrac{i_{13} + i_{14} + i_{15}}{3}$ \\[8pt]
        & Need for Avoidance of Similarity & $\dfrac{i_{16} + i_{17} + i_{18}}{3}$ \\[8pt]
        & Risk Preferences & $\dfrac{i_{19} + i_{20} + i_{21}}{3}$ \\[8pt]
        & Positive Attitudes Towards Advertising & $\dfrac{i_{22} + i_{23} + i_{24}}{3}$ \\[8pt]
        & Need for Cognition & $\dfrac{i_{25} + i_{26} + i_{27}}{3}$ \\[8pt]
        & Need for Uniqueness & $\dfrac{i_{28} + i_{29} + i_{30}}{3}$ \\
      \midrule
      \multirow{5}{=}{\raggedright\textbf{TEIQue-SF} \\ \footnotesize{(1--7 range)} \\ \footnotesize{\textit{Reverse items:}} $i_2, i_4, i_5, i_7, i_8, i_{10}, i_{12},$ $i_{13},\newline i_{14}, i_{16}, i_{18}, i_{22}, i_{25}, i_{26}, i_{28}$} 
        & Well-Being & $\dfrac{i_5 + i_{20} + i_9 + i_{24} + i_{12} + i_{27}}{6}$ \\[8pt]
        & Self-Control & $\dfrac{i_4 + i_{19} + i_7 + i_{22} + i_{15} + i_{30}}{6}$ \\[8pt]
        & Emotionality & $\dfrac{i_1 + i_{16} + i_2 + i_{17} + i_8 + i_{23} + i_{13} + i_{28}}{8}$ \\[8pt]
        & Sociability & $\dfrac{i_6 + i_{21} + i_{10} + i_{25} + i_{11} + i_{26}}{6}$ \\[8pt]
        & Total TEI & $\dfrac{\sum_{k=1}^{30} i_k}{30}$ \\
      \bottomrule
    \end{tabular}
\end{table}

\subsubsection{Email feature provenance and processing (Groups A--E)}\label{subsec:annotation}

The 143 columns of the email feature matrix belong to five distinct provenance groups, labeled A--E in \cref{tab:feature_provenance} and in the feature dictionaries in \crefrange{tab:email_features_1}{tab:email_features_4}. Groups A (eight study metadata fields) and B (four stimulus-design descriptors) originate in stimulus construction. Group D comprises 27 content and presentation cues directly coded during corpus preparation; their values are imported into the release without LLM-assisted review or computational re-extraction. During post-processing, the Python pipeline derives Group C (81 deterministic features) from the previously prepared stimuli. Group E comprises 23 contextual semantic descriptors for which three recorded LLM readings were followed by two separate human review series and adjudication; only these 23 descriptors are included in the reported inter-reviewer agreement analysis. The released DVC workflow replays the four design descriptors and 27 directly coded cues from their study-source values, rather than computing them retrospectively. Neither participant characteristics nor participant responses were used to calculate or annotate any email feature.

\begin{table}[t]
\centering
\small
\caption{Provenance groups of the 143 columns in \texttt{emails.csv}. Counts reflect the released feature catalog and are mutually exclusive.}
\label{tab:feature_provenance}
\begin{tabular}{@{}cp{0.24\linewidth}cp{0.50\linewidth}@{}}
\toprule
\textbf{Group} & \textbf{Feature category} & \textbf{Fields} & \textbf{Acquisition and release route} \\
\midrule
A & Study metadata & 8 & Stimulus identifiers, ground-truth class, pairing, displayed sender, subject, and HTML; retained from corpus construction. \\
B & Stimulus-design descriptors & 4 & Topic, intended difficulty, emotional trigger, and persuasion principle defined at design time; replayed from the study source. \\
C & Deterministic features & 81 & Computed by six Python modules for text, HTML, URLs, lexical cues, readability, and sentiment. \\
D & Directly coded cues & 27 & Content and presentation cues identified or counted during corpus preparation; replayed from the study source without the Group E review protocol. \\
E & LLM-assisted semantic descriptors & 23 & Three recorded model readings, separate ratings by two human reviewers, and adjudicated final values. \\
\midrule
\textbf{Total} & & \textbf{143} & \\
\bottomrule
\end{tabular}
\end{table}

\paragraph{Group A: study metadata}
The eight Group A columns retain the stimulus identifiers, ground-truth class, pair membership and counterpart identifier, displayed sender name and address, subject, and HTML content established during corpus construction. Their values are source records rather than features recomputed from the message text.

\paragraph{Group B: stimulus-design descriptors}
Four categorical fields describing the communication topic, intended difficulty, emotional trigger, and persuasion principle capture design-time choices made when the stimuli were constructed. They are imported from the study source and are not derived retrospectively from deterministic cue counts, nor included in the inter-reviewer agreement for Group E.

\paragraph{Group C: deterministic feature extraction}
The 81 deterministic features are computed by a Python pipeline of fixed rules, organized in six modules, using only the subject, the normalized visible message body, the original HTML markup, and the URL strings contained in each stimulus. The same input always yields the same output under the documented software environment. Whenever a measure is undefined (for instance, a ratio with a zero denominator or a URL-based feature for an email without links), the value is left blank rather than set to zero.

\subparagraph{Message-text, lexical, readability, and sentiment features} Four modules describe the language of the message. The text-composition and pattern module (22 features) measures the length of the subject and body in characters and in word tokens (Unicode alphabetic sequences, with internal apostrophes and hyphens retained and purely numeric tokens excluded). The body is segmented into sentences using an NLTK Punkt tokenizer configured with project-defined abbreviations, without loading a pretrained English model. Dots within URLs and email addresses are protected during sentence segmentation, and sentence- and word-level averages are derived from the resulting counts. Style is summarized by the share of uppercase letters among cased letters, the number of fully uppercase tokens, the number of exclamation marks, question marks, digits, and special or non-ASCII characters, and the share of word tokens that contain no vowel. Regular expressions count email addresses, dates (numeric and written formats), currency amounts and standalone currency terms, alphanumeric reference codes (long tokens mixing letters and digits), and unreplaced single-brace template placeholders, after removing URLs, email addresses, and date spans where they would cause double counting; a simple pattern flags greetings that appear to address the recipient by personal name, and two fixed financial terms are counted as whole words. The lexical module (ten features) counts matches of fixed phrase lexicons for ten themes (urgency, threats or loss, gains or rewards, promotions, workflow tasks, internal business communication, employment, account security, financial matters, and explicit action requests) in the subject and visible body, retaining the longest non-overlapping match at each position. The readability and orthography module (four features) comprises three standard English readability indices, computed from word, sentence, syllable, and character counts, and the number of word tokens absent from the CMU Pronouncing Dictionary and the TextBlob word list, considering only tokens of at least three letters that are not fully uppercase, and excluding URLs, email addresses, and a frozen list of brand names. The sentiment module (two features) provides the polarity and subjectivity scores returned by the TextBlob lexicon-based analyzer. For the Automated Readability Index (ARI), the pipeline uses a different word-count convention from the Flesch indices: $\mathrm{ARI}=4.71(C/W)+0.5(W/S)-21.43$, where $C$ counts alphanumeric characters in the normalized visible body, $W$ counts whitespace-delimited tokens containing at least one alphanumeric character, and $S$ counts sentences identified by the pipeline's sentence tokenizer. The Flesch measures instead use the alphabetic word tokenizer described above. These implementation-specific counting conventions are also documented in the feature catalog.

\subparagraph{HTML-structure features} The HTML-structure module (13 features) parses the markup and counts images, tables, vector graphics, hyperlinks, hyperlinks with empty or fragment-only destinations, mail-to links, button-like elements (explicit button elements, inputs of type button or submit, and anchors identified through style, class, or role heuristics), and comment nodes, together with the length of the source in characters.
Link-related fields also count the web links found both in anchors and in plain text, the number of distinct registrable domains among their destinations (resolved with the Public Suffix List), the anchors with supported web URL destinations whose visible text matches a list of call-to-action phrases, and whether any destination domain differs from the displayed sender domain; the latter is left blank when no comparison is possible.

\subparagraph{Link and URL features} The URL module (30 features) is computed on every extracted web URL after parsing it into scheme, hostname, registrable domain, path, and query. Anchors whose visible text is itself a URL are compared with their actual destination at the full-URL level, and the number of distinct normalized URLs is recorded. Lexical and structural properties of each URL are then measured: total, hostname, domain, and path length, mean length of the hostname labels, number of subdomains, counts of digits, hyphens, underscores, at-signs, and other non-alphanumeric characters, the digit-to-letter ratio, the number of terms from a fixed list of security-related words, the number of query parameters, the Shannon entropy of the characters of the URL and of its non-alphanumeric characters, and the longest alphabetic and digit runs in the hostname. These per-URL values are aggregated into one value per email, mostly as the maximum across links (and the mean for URL length), so that the field reflects the most extreme link in the message. A further set of indicators records whether at least one extracted web URL uses an explicit HTTP or HTTPS scheme, has an IP-address host, contains a hyphen anywhere in the hostname (including subdomains), contains one of four action-related substrings (\texttt{click}, \texttt{here}, \texttt{login}, or \texttt{update}), contains a recognizable domain-like string in its query, or has a recognized top-level-domain-like mention in a subdomain or path. The latter two are lexical heuristics, not evidence that a destination is malicious. The field named \texttt{url\_scheme\_unknown\_any} denotes a supported web URL without an explicit HTTP(S) scheme (for example, one beginning with \texttt{www.} or \texttt{//}); it does not classify unsupported protocols such as FTP. Security-related URL word counts are case-insensitive substring occurrences rather than whole-word matches.

\paragraph{Group D: directly coded content and presentation cues}
The 27 Group D descriptors record characteristics identified during the original preparation of the displayed sender attributes, email text, and visual presentation. 
These features are directly described by NIST~\cite{Dawkins2023NISTPhish} to quantitatively compute the Phish Score for an email as a linear combination~\cite{steves2020phishscale}.
They were obtained through direct inspection rather than automated extraction or LLM-assisted annotation, and they were not necessarily experimentally manipulated or balanced. Some required qualitative judgments, such as the perceived professionalism of the design or plausibility of an offer. Ten descriptors are binary indicators of characteristics such as sender identity, branding, personalization, or work-related context. The remaining 17 record counts of cues such as language errors, inconsistencies, non-explicit link destinations, brand imitation, security symbols, requests for sensitive information, time pressure, threats, and implausible or time-limited offers. These source-coded judgments describe the simulated stimulus rather than independently verified infrastructure properties and are not covered by the Group E agreement coefficients.

\paragraph{Group E: LLM-assisted semantic annotation}

The remaining 23 columns describe contextual properties of the subject and normalized visible email text. They were generated as recorded language-model proposals, then reviewed by two human assessors and finalized through adjudication. This process applies only to Group E, not to Groups A--D.

\subparagraph{Semantic descriptor definitions} The 23 descriptors considered in the documented LLM-assisted semantic review are coded on the subject and normalized visible text only. Twelve are ordinal contextual dimensions rated on a five-point scale from 0 (absent) to 4 (very strong), each anchored to a written definition (for example, the rating of consequence severity concerns only explicitly stated consequences, and that of contextual plausibility concerns the internal coherence of the message, not the authenticity of its sender). Six binary indicators record whether the text evidences each of six persuasion principles, and four record whether it evidences each of four emotional cues; each is evaluated independently, so several can be present in the same message. Finally, one three-class descriptor labels the overall valence of the message as negative, neutral, or positive; unlike the lexicon-based sentiment scores above, it is a holistic judgment of the whole message.

\subparagraph{Recorded proposals and optional API reannotation}

The initial semantic proposals were produced through three repeated readings of each email by the same ChatGPT assistant. These readings took place in a shared conversational context; they should not be interpreted as independent model outputs from separately trained models, independent human ratings, or three blinded assessments. The released DVC workflow uses the recorded readings and their resulting majority values (\texttt{annotate\_semantic.method = recorded}), without calling an external language-model API to reconstruct the original data. The source records preserve the individual proposed values, but the complete historical conversation prompts and model execution settings are not archived as a verbatim API log.

Separately, the released Python software implements an optional procedure to generate \emph{new} annotations using the OpenAI API. In this mode, each email is evaluated in three separate requests using predefined \emph{holistic}, \emph{conservative}, and \emph{contextual} instructions; the subject, normalized visible text, and coding rubric are supplied, and replies are validated against the descriptor schema. These implementation-specific lenses and API settings document a reproducible reannotation procedure and should not be presented as a literal record of the prompts or API calls used to produce the original published labels. Neither participant responses nor ground-truth phishing labels are provided as annotation inputs. The three recorded readings and the majority outcome are archived for Group E; equivalent vote records are not available for Group D.

\subparagraph{Majority decision rule}

The three readings of each descriptor are combined by majority vote. Let $z_{ef}^{(r)}$ be the label assigned to email $e$ and feature $f$ under perspective $r\in\{1,2,3\}$. The provisional label is
\begin{equation}
\widehat{a}_{ef}=\begin{cases}
  v, & \displaystyle\sum_{r=1}^{3}\mathbb{I}(z_{ef}^{(r)}=v)\geq 2,\\
  \mathrm{NA}, & \text{if no value receives a majority}.
\end{cases}
\end{equation}
Here $v$ is an admissible value and $\mathbb{I}$ denotes the indicator function. For ordinal or binary semantic labels, at least two readings must return the same admissible value; ordinal scores are not averaged or rounded to resolve ties. A descriptor with no majority is left without a provisional label, and its value is assigned by the human assessors.

\subparagraph{Human review and adjudication} The semantic review grid contains $36\times23=828$ email--descriptor pairs. Two human reviewers each examined all 828 email--descriptor combinations, with the corresponding LLM-proposed label visible during assessment. They independently verified or revised the proposed labels before comparing their judgments. The 26 disagreements between the two reviewers were then discussed and resolved through adjudication, and the consensus value was stored separately from both initial ratings. The consensus is used to update the 23 semantic fields only, not the four design descriptors, 27 directly coded cues, 81 deterministic fields, or eight metadata fields. The reviewer-specific pre-adjudication ratings and consensus records are retained and passed domain and completeness checks. Because both reviewers could see the LLM proposal, the reported inter-reviewer agreement measures consistency of human verification of model-proposed labels, not agreement between annotators blinded to model output. Detailed contemporaneous rationales for all adjudications were not retained, limiting independent reconstruction of individual consensus decisions.

\subparagraph{Inter-reviewer agreement} Inter-annotator reliability for the 23 semantic descriptors is measured on the independent \emph{pre-adjudication} ratings. Cohen's $\kappa$ is calculated separately for each descriptor: quadratic-weighted $\kappa$ for the 12 ordinal 0--4 ratings, and unweighted $\kappa$ for the ten binary and one three-category sentiment variables. Pairs with a genuinely unobservable (\texttt{NA}) rating are excluded and counted separately. Each descriptor is reported with its number of comparable pairs, exact observed agreement, disagreements, $\kappa$ (or undefined status), and weighting. The study-level summary is the median of estimable feature-level coefficients and its interquartile range, not a pooled $\kappa$ over heterogeneous scales. The model's three readings are proposals, not independent raters.

\subparagraph{Reproducibility of semantic annotation} Human annotation is inherently difficult to reproduce: independent assessors may reach different judgments even when they follow the same rubric. The released software supports source-label replay and analysis of a separately documented human review; replay of stored values alone does not establish the provenance or independence of the human labels. We do provide interfaces for generating new candidate labels with an LLM, but these proposals are only a starting point and must still go through human review before they can replace the released values.

\section{Data Records}\label{sec:data-records}

The dataset is released as three comma-separated files~\cite{Desolda2026Dataset}, summarized in \cref{tab:released_files}. The first two describe the two entities of the study, the 36 email stimuli and the 541 retained participants, with one row per entity; the third contains the 6,479 evaluations of emails by participants. The primary keys are \texttt{id} in the email table and \texttt{user\_id} in the participant table, which the response table references through \texttt{email\_id} and \texttt{user\_id}. The response file additionally repeats the attributes of both tables for each evaluation, which makes it redundant by design: the email and participant tables can be used on their own, or linked to the evaluations through these keys. All files are plain UTF-8 text with a header row, a comma as the separator, a period as the decimal separator; fields are quoted only where needed (the HTML content of the emails contains commas and double quotes, the latter escaped by doubling). Missing values, which occur only in email-level fields, are left empty. The email and response files begin with a UTF-8 byte-order mark and use Windows (CRLF) line endings, whereas the participant file has neither, which may need to be specified when importing the files with some tools.

\begin{table}[t]
\centering
\footnotesize
\caption{Files of the released dataset.}\label{tab:released_files}
\begin{tabular}{@{}p{0.29\linewidth}p{0.17\linewidth}rrp{0.20\linewidth}c@{}}
\toprule
\textbf{File} & \textbf{One row per} & \textbf{Rows} & \textbf{Columns} & \textbf{Keys} & \textbf{Details} \\
\midrule
\texttt{emails.csv} & email stimulus & 36 & 143 & \texttt{id} & \crefrange{tab:email_features_1}{tab:email_features_4} \\
\texttt{users.csv} & participant & 541 & 29 & \texttt{user\_id} & \cref{tab:user_features} \\
\texttt{users\_responses\_to\_emails.csv} & participant--email evaluation & 6,479 & 175 & \texttt{ID}; foreign: \texttt{user\_id}, \texttt{email\_id} & \cref{tab:response_features} \\
\bottomrule
\end{tabular}
\end{table}

\subsection{Email table (\texttt{emails.csv})}\label{subsec:email_records}
The file \texttt{emails.csv} contains one record for each of the 36 stimuli and 143 columns, with \texttt{id} as its primary key. The column \texttt{content} stores the HTML source of each message in a quoted CSV field, preserving embedded line breaks. Most HTML image references use external HTTP(S) URLs, although some use a CID or relative path; consequently, not all image resources will necessarily render when the HTML is reused without its original supporting assets. \crefrange{tab:email_features_1}{tab:email_features_4} list each column together with its type, admissible values or observed range, and meaning. The rows are grouped by the five provenance categories (Groups A--E) defined in \cref{tab:feature_provenance}, rather than in CSV column order. Although the variables belong to a single file, their description is split across four tables to fit the length constraints of the journal. Pair membership is recorded explicitly through \texttt{counterpart} and \texttt{counterpart\_email\_id}, rather than inferred from sender names or addresses, and the 12 unpaired emails have a blank counterpart identifier. The binary indicators among the directly coded cues are stored as \texttt{True}/\texttt{False}, whereas the deterministic and semantic indicators are coded 0/1. A blank cell denotes a value that is undefined or unavailable, not zero; for example, per-URL statistics without an applicable link are blank for the two emails that contain no web link. Variable names carry the prefix of their family (\texttt{html\_}, \texttt{url\_}, \texttt{lex\_}, \texttt{sem\_}), and, within the \texttt{url\_} family, the suffixes \texttt{\_max} and \texttt{\_mean} denote the maximum and the mean over the URLs of a message, while \texttt{\_any} denotes that at least one URL satisfies the condition. In the supplied 23-descriptor consensus records, \texttt{sem\_internal\_communication\_cues\_final} and \texttt{sem\_et\_anger\_final} remain zero for all 36 emails, while \texttt{sem\_pp\_social\_proof\_final} is positive for one message. These distributions were verified against the materialized final DVC dataset. The sender fields report the displayed identity, not an authenticated one, and the annotated cues describe the text of the stimuli, not the reactions of participants or verified properties of real senders.

\begin{table}[p]
\centering
\fontsize{7.3}{8.3}\selectfont
\caption{Variables of \texttt{emails.csv} (part 1 of 4): Group A study metadata (including HTML content), Group B stimulus-design categorical descriptors, and Group D directly coded content and presentation cues. The table reports the data type, the admissible values (categorical, binary, and ordinal variables) or observed minimum--maximum (counts and continuous measures; decimals rounded to two places), and the meaning of each variable. Stimulus-design descriptors and directly coded cue values are distinct from the LLM-assisted semantic review. $\dagger$: blank for at least one email in the released data.}\label{tab:email_features_1}
\begin{tabular}{@{}p{0.27\linewidth}p{0.08\linewidth}p{0.15\linewidth}p{0.40\linewidth}@{}}
\toprule
\textbf{Variable} & \textbf{Type} & \textbf{Values} & \textbf{Meaning} \\
\midrule
\multicolumn{4}{@{}l}{\textit{Group A: study metadata (8)}} \\
\midrule
\texttt{id} & integer & 1--36 & Unique identifier of the email stimulus; primary key of the table. \\
\texttt{phishing} & integer & 0/1 & Ground-truth class assigned at design time (1: phishing; 0: legitimate). \\
\texttt{counterpart} & integer & 0/1 & Whether the email belongs to a phishing--legitimate pair (1) or not (0). \\
\texttt{counterpart\_email\_id}\textsuperscript{$\dagger$} & integer & email \texttt{id} & \texttt{id} of the paired email; blank for unpaired emails. \\
\texttt{from\_name} & string & free text & Sender display name shown to the recipient (not an authenticated identity). \\
\texttt{from\_email} & string & free text & Sender address shown to the recipient (not an authenticated address). \\
\texttt{subject} & string & free text & Subject line of the email. \\
\texttt{content} & string & HTML source & HTML source of the email message, including line breaks (1,382--51,039 characters in the released CSV). \\
\midrule
\multicolumn{4}{@{}l}{\textit{Group B: stimulus-design descriptors (4)}} \\
\midrule
\texttt{topic} & string & six topics & Communication scenario: \texttt{Suspicious activity}, \texttt{Payment required}, \texttt{Failed login attempts}, \texttt{Gift card}, \texttt{Action required}, or \texttt{Tracking information}. \\
\texttt{difficulty\_level} & string & \texttt{easy}, \texttt{medium}, \texttt{hard} & Intended difficulty of the stimulus. \\
\texttt{emotional\_trigger} & string & \texttt{Fear}, \texttt{Happiness}, \texttt{Surprise} & Dominant emotional theme of the message. \\
\texttt{persuasion\_principle} & string & \texttt{Authority}, \texttt{Scarcity}, \texttt{Reciprocity} & Main persuasion principle of the message. \\
\midrule
\multicolumn{4}{@{}l}{\textit{Group D: directly coded content and presentation cues (27)}} \\
\midrule
\texttt{sender\_name\_unrelated} & boolean & True/False & Sender display name does not fit the represented sender or context. \\
\texttt{similar\_domain\_used} & boolean & True/False & Sender domain resembles another expected or recognized domain. \\
\texttt{branding\_elements\_missing} & boolean & True/False & Expected branding elements are absent. \\
\texttt{design\_unprofessional} & boolean & True/False & Presentation judged visually unprofessional during corpus preparation, for example because of poor layout or inconsistent formatting. \\
\texttt{missing\_generic\_greeting} & boolean & True/False & True if the message contains no opening greeting; False if a greeting, including a generic one, is present. \\
\texttt{missing\_personalization} & boolean & True/False & Recipient-specific personalization is absent. \\
\texttt{missing\_sender\_detail} & boolean & True/False & Sender identification or contact details are missing. \\
\texttt{work\_related} & boolean & True/False & Message concerns work or professional activities. \\
\texttt{from\_authority} & boolean & True/False & Sender is presented as an authority or institution. \\
\texttt{spelling\_errors\_count} & integer & 0--3 & Spelling errors annotated in the email. \\
\texttt{grammar\_errors\_count} & integer & 0--3 & Grammatical errors annotated in the email. \\
\texttt{inconsistencies\_count} & integer & 0--7 & Internal inconsistencies annotated in the message. \\
\texttt{dangerous\_attachments\_count} & integer & 0--1 & Visually represented attachments with potentially dangerous or suspicious characteristics. No actual malicious attachments were included. \\
\texttt{hidden\_url\_text\_count} & integer & 1--11 & Links whose visible text does not explicitly reveal their destination, including generic link labels and placeholder destinations; not necessarily deceptive or malicious. \\
\texttt{similar\_domain\_links\_count} & integer & 0--1 & Links using domains similar to an expected domain. \\
\texttt{branding\_imitation\_count} & integer & 0--1 & Instances of brand imitation. \\
\texttt{branding\_outdated\_count} & integer & 0--1 & Cues of outdated branding. \\
\texttt{fake\_security\_icons\_count} & integer & 0--1 & Deceptive security icons or symbols. \\
\texttt{legal\_language\_count} & integer & 0--2 & Legal or regulatory wording cues. \\
\texttt{unrelated\_detail\_count} & integer & 0--1 & Details judged clearly irrelevant to the main communicative purpose of the message. \\
\texttt{sensitive\_info\_requests\_count} & integer & 0--2 & Requests for sensitive or confidential information. \\
\texttt{time\_pressure\_count} & integer & 0--4 & Cues pressuring the recipient to act quickly. \\
\texttt{threats\_count} & integer & 0--1 & Threats or statements of negative consequences. \\
\texttt{help\_appeals\_count} & integer & 0--1 & Appeals asking the recipient for help. \\
\texttt{too\_good\_to\_be\_true\_offers\_count} & integer & 0--1 & Offers judged clearly disproportionate, implausible, or unrealistic during corpus preparation. \\
\texttt{personalized\_offer} & boolean & True/False & Offer framed as tailored to the recipient. \\
\texttt{limited\_time\_offer\_count} & integer & 0--1 & Offers restricted by a stated time limit. \\
\bottomrule
\end{tabular}
\end{table}

\begin{table}[p]
\centering
\scriptsize
\caption{Variables of \texttt{emails.csv} (part 2 of 4): Group C deterministic text and HTML features. Notation as in \cref{tab:email_features_1}. $\dagger$: blank for at least one email in the released data.}\label{tab:email_features_2}
\begin{tabular}{@{}p{0.27\linewidth}p{0.08\linewidth}p{0.15\linewidth}p{0.40\linewidth}@{}}
\toprule
\textbf{Variable} & \textbf{Type} & \textbf{Values} & \textbf{Meaning} \\
\midrule
\multicolumn{4}{@{}l}{\textit{Group C: deterministic text (22)}} \\
\midrule
\texttt{subject\_chars} & integer & 19--65 & Characters in the subject. \\
\texttt{subject\_words} & integer & 2--12 & Word tokens in the subject. \\
\texttt{body\_chars} & integer & 199--2847 & Characters in the normalized visible body. \\
\texttt{body\_words} & integer & 34--426 & Word tokens in the normalized visible body. \\
\texttt{sentence\_count} & integer & 3--27 & Sentences in the body (automatic segmentation). \\
\texttt{mean\_sentence\_words} & float & 8.5--26 & Mean word tokens per sentence. \\
\texttt{mean\_word\_chars} & float & 4.47--5.66 & Mean alphabetic characters per word token. \\
\texttt{uppercase\_ratio} & float & 0.04--0.43 & Share of uppercase letters among the cased body letters. \\
\texttt{all\_caps\_tokens} & integer & 0--19 & Fully uppercase tokens of at least two letters. \\
\texttt{exclamation\_count} & integer & 0--3 & Exclamation marks in the visible body. \\
\texttt{question\_count} & integer & 0--2 & Question marks in the visible body. \\
\texttt{digit\_count} & integer & 0--92 & Digits in the visible body. \\
\texttt{explicit\_email\_count} & integer & 0--1 & Email addresses written in the message text. \\
\texttt{date\_count} & integer & 0--2 & Date-like expressions matched by fixed patterns. \\
\texttt{currency\_count} & integer & 0--6 & Currency expressions, including amounts with currency symbols and standalone currency terms. \\
\texttt{reference\_count} & integer & 0--2 & Alphanumeric reference codes (at least seven characters, mixing letters and digits). \\
\texttt{placeholder\_single\_brace\_count} & integer & 0--1 & Single-brace template placeholders (e.g., \texttt{\{NAME\}}). \\
\texttt{named\_greeting} & integer & 0/1 & Greeting that appears to contain a personal name (heuristic). \\
\texttt{body\_no\_vowel\_ratio} & float & 0--0.1 & Share of body word tokens containing no vowel (a, e, i, o, u or y). \\
\texttt{special\_chars\_body} & integer & 5--74 & Selected special or non-ASCII characters in the visible body. \\
\texttt{body\_account\_count} & integer & 0--7 & Whole-word occurrences of \texttt{account} in the body. \\
\texttt{body\_bank\_count} & integer & 0--9 & Whole-word occurrences of \texttt{bank} in the body. \\
\midrule
\multicolumn{4}{@{}l}{\textit{Group C: deterministic HTML (13)}} \\
\midrule
\texttt{image\_count\_html} & integer & 0--9 & \texttt{img} elements in the HTML. \\
\texttt{table\_count\_html} & integer & 0--57 & \texttt{table} elements in the HTML. \\
\texttt{html\_svg\_count} & integer & 0--1 & \texttt{svg} elements in the HTML. \\
\texttt{html\_anchor\_count} & integer & 1--17 & Anchors with an \texttt{href} attribute. \\
\texttt{html\_placeholder\_anchor\_count} & integer & 0--11 & Anchors with an empty or fragment-only destination. \\
\texttt{html\_mailto\_count} & integer & 0--1 & \texttt{mailto:} anchors. \\
\texttt{link\_count} & integer & 0--17 & Web URL occurrences found in anchors and in plain text. \\
\texttt{unique\_link\_domains} & integer & 0--6 & Distinct registrable domains among the link destinations. \\
\texttt{cta\_anchor\_count} & integer & 0--2 & Anchors with supported web URL destinations whose visible text matches a call-to-action phrase; fragment-only links are excluded. \\
\texttt{sender\_link\_domain\_mismatch}\textsuperscript{$\dagger$} & integer & 0/1 & At least one destination domain differs from the displayed sender domain. \\
\texttt{html\_button\_like\_count} & integer & 0--2 & Button elements, button/submit inputs, and anchors classified as button-like using HTML attributes or style heuristics. \\
\texttt{html\_comment\_count} & integer & 0--95 & HTML comment nodes. \\
\texttt{html\_source\_chars} & integer & 1382--51039 & Length of the HTML source in characters. \\
\bottomrule
\end{tabular}
\end{table}

\begin{table}[p]
\centering
\scriptsize
\caption{Variables of \texttt{emails.csv} (part 3 of 4): Group C deterministic URL and lexical features. Notation as in \cref{tab:email_features_1}. $\dagger$: blank for at least one email in the released data.}\label{tab:email_features_3}
\begin{tabular}{@{}p{0.27\linewidth}p{0.08\linewidth}p{0.15\linewidth}p{0.40\linewidth}@{}}
\toprule
\textbf{Variable} & \textbf{Type} & \textbf{Values} & \textbf{Meaning} \\
\midrule
\multicolumn{4}{@{}l}{\textit{Group C: deterministic URL (30)}} \\
\midrule
\texttt{url\_display\_comparable\_count} & integer & 0--2 & Anchors whose visible text is a comparable web URL. \\
\texttt{url\_display\_full\_mismatch\_count} & integer & 0--2 & Comparable anchors whose displayed URL differs from the destination. \\
\texttt{url\_unique\_count} & integer & 0--14 & Distinct normalized URLs. \\
\texttt{url\_length\_max}\textsuperscript{$\dagger$} & integer & 20--972 & Maximum URL length. \\
\texttt{url\_length\_mean}\textsuperscript{$\dagger$} & float & 20--650.73 & Mean URL length. \\
\texttt{url\_hostname\_length\_max}\textsuperscript{$\dagger$} & integer & 9--43 & Maximum hostname length. \\
\texttt{url\_domain\_length\_max}\textsuperscript{$\dagger$} & integer & 6--24 & Maximum registrable-domain length. \\
\texttt{url\_path\_length\_max}\textsuperscript{$\dagger$} & integer & 0--255 & Maximum path length. \\
\texttt{url\_domain\_token\_mean\_chars\_max}\textsuperscript{$\dagger$} & float & 1.75--10 & Maximum of the mean hostname-label length. \\
\texttt{url\_subdomain\_count\_max}\textsuperscript{$\dagger$} & integer & 0--3 & Maximum number of subdomains. \\
\texttt{url\_digit\_count\_max}\textsuperscript{$\dagger$} & integer & 0--387 & Maximum number of digits. \\
\texttt{url\_digit\_letter\_ratio\_max}\textsuperscript{$\dagger$} & float & 0--1.2 & Maximum digit-to-letter ratio. \\
\texttt{url\_dash\_count\_max}\textsuperscript{$\dagger$} & integer & 0--40 & Maximum number of hyphens. \\
\texttt{url\_underscore\_count\_max}\textsuperscript{$\dagger$} & integer & 0--22 & Maximum number of underscores. \\
\texttt{url\_at\_count\_max}\textsuperscript{$\dagger$} & integer & 0--1 & Maximum number of at-signs. \\
\texttt{url\_special\_count\_max}\textsuperscript{$\dagger$} & integer & 5--124 & Maximum number of non-alphanumeric characters. \\
\texttt{url\_sensitive\_word\_count\_max}\textsuperscript{$\dagger$} & integer & 0--4 & Maximum case-insensitive occurrences of eight security-related substrings; not necessarily whole words. \\
\texttt{url\_query\_component\_count\_max}\textsuperscript{$\dagger$} & integer & 0--25 & Maximum number of query components. \\
\texttt{url\_entropy\_max}\textsuperscript{$\dagger$} & float & 3.65--5.96 & Maximum Shannon entropy of the URL characters (bits per character). \\
\texttt{url\_special\_entropy\_max}\textsuperscript{$\dagger$} & float & 1.38--3.01 & Maximum Shannon entropy of the non-alphanumeric URL characters. \\
\texttt{url\_longest\_hostname\_word\_max}\textsuperscript{$\dagger$} & integer & 0--15 & Maximum length of the longest alphabetic run in the hostname. \\
\texttt{url\_longest\_hostname\_number\_max}\textsuperscript{$\dagger$} & integer & 0--3 & Maximum length of the longest digit run in the hostname. \\
\texttt{url\_is\_http\_any}\textsuperscript{$\dagger$} & integer & 0/1 & At least one extracted URL has: an explicit HTTP scheme. \\
\texttt{url\_is\_https\_any}\textsuperscript{$\dagger$} & integer & 0/1 & At least one extracted URL has: an explicit HTTPS scheme. \\
\texttt{url\_is\_ip\_any}\textsuperscript{$\dagger$} & integer & 0/1 & At least one extracted URL has: an IP-address host. \\
\texttt{url\_has\_domain\_dash\_any}\textsuperscript{$\dagger$} & integer & 0/1 & At least one URL has a hyphen anywhere in the hostname, including subdomains. \\
\texttt{url\_action\_word\_present\_any}\textsuperscript{$\dagger$} & integer & 0/1 & URL contains \texttt{click}, \texttt{here}, \texttt{login}, or \texttt{update} as a case-insensitive substring. \\
\texttt{url\_nested\_link\_present\_any}\textsuperscript{$\dagger$} & integer & 0/1 & Query contains a recognizable domain-like substring; a complete nested URL is not required. \\
\texttt{url\_mispositioned\_tld\_any}\textsuperscript{$\dagger$} & integer & 0/1 & Heuristic TLD-like mention in a subdomain or path; not a verified anomaly. \\
\texttt{url\_scheme\_unknown\_any}\textsuperscript{$\dagger$} & integer & 0/1 & At least one supported web URL lacks an explicit HTTP(S) scheme; unsupported protocols are excluded. \\
\midrule
\multicolumn{4}{@{}l}{\textit{Group C: deterministic lexical (10)}} \\
\midrule
\texttt{lex\_urgency\_count} & integer & 0--4 & Phrase matches related to urgency, deadlines, and time pressure. \\
\texttt{lex\_threat\_loss\_count} & integer & 0--3 & Phrase matches related to threats, penalties, and loss. \\
\texttt{lex\_gain\_reward\_count} & integer & 0--5 & Phrase matches related to gains and rewards. \\
\texttt{lex\_promotion\_count} & integer & 0--3 & Phrase matches related to commercial offers and promotions. \\
\texttt{lex\_workflow\_count} & integer & 0--4 & Phrase matches related to routine workflows and administrative tasks. \\
\texttt{lex\_internal\_count} & integer & 0--2 & Phrase matches related to internal business communication. \\
\texttt{lex\_employment\_count} & integer & 0--1 & Phrase matches related to employment and HR matters. \\
\texttt{lex\_security\_count} & integer & 0--7 & Phrase matches related to account and security matters. \\
\texttt{lex\_financial\_count} & integer & 0--12 & Phrase matches related to financial transactions and money. \\
\texttt{lex\_action\_count} & integer & 0--9 & Phrase matches related to explicit action requests. \\
\bottomrule
\end{tabular}
\end{table}

\begin{table}[p]
\centering
\scriptsize
\caption{Variables of \texttt{emails.csv} (part 4 of 4): Group C deterministic readability and sentiment measures, and Group E LLM-assisted semantic descriptors. Notation as in \cref{tab:email_features_1}.}\label{tab:email_features_4}
\begin{tabular}{@{}p{0.27\linewidth}p{0.08\linewidth}p{0.15\linewidth}p{0.40\linewidth}@{}}
\toprule
\textbf{Variable} & \textbf{Type} & \textbf{Values} & \textbf{Meaning} \\
\midrule
\multicolumn{4}{@{}l}{\textit{Group C: deterministic readability (4)}} \\
\midrule
\texttt{flesch\_reading\_ease} & float & 24.67--76.28 & Flesch Reading Ease; higher values indicate easier text. \\
\texttt{flesch\_kincaid\_grade} & float & 4.73--13.82 & Flesch--Kincaid approximate US grade level. \\
\texttt{automated\_readability\_index} & float & 5.5--16.16 & ARI using alphanumeric characters and whitespace-delimited word tokens (see Methods). \\
\texttt{spelling\_unknown\_token\_count} & integer & 0--14 & Word tokens not found in the English spelling dictionaries. \\
\midrule
\multicolumn{4}{@{}l}{\textit{Group C: deterministic lexical sentiment (2)}} \\
\midrule
\texttt{sentiment\_valence} & float & -0.11--0.5 & Lexicon-based polarity, from $-1$ (negative) to $+1$ (positive). \\
\texttt{sentiment\_subjectivity} & float & 0--0.88 & Lexicon-based subjectivity, from 0 (objective) to 1 (subjective). \\
\midrule
\multicolumn{4}{@{}l}{\textit{Group E: LLM-assisted contextual semantics (12)}} \\
\midrule
\texttt{sem\_organizational\_relevance\_final} & integer & 0--4 & Workplace or organizational relevance. Ordinal rating. \\
\texttt{sem\_routine\_workflow\_mimicry\_final} & integer & 0--4 & Resemblance to a routine procedural or service task. Ordinal rating. \\
\texttt{sem\_personalization\_final} & integer & 0--4 & Recipient- or transaction-specific details. Ordinal rating. \\
\texttt{sem\_contextual\_plausibility\_final} & integer & 0--4 & Internal coherence of the message (not authenticity). Ordinal rating. \\
\texttt{sem\_action\_specificity\_final} & integer & 0--4 & Concreteness of the requested action. Ordinal rating. \\
\texttt{sem\_consequence\_severity\_final} & integer & 0--4 & Severity of explicitly stated negative consequences. Ordinal rating. \\
\texttt{sem\_urgency\_final} & integer & 0--4 & Explicit temporal pressure or demand for immediacy. Ordinal rating. \\
\texttt{sem\_promotional\_style\_final} & integer & 0--4 & Promotions, incentives, prizes, and offers. Ordinal rating. \\
\texttt{sem\_internal\_communication\_cues\_final} & integer & 0--4 & Employee-to-employee communication cues. Ordinal rating. \\
\texttt{sem\_employment\_relevance\_final} & integer & 0--4 & Employment or HR-related content. Ordinal rating. \\
\texttt{sem\_security\_relevance\_final} & integer & 0--4 & Login, account safety, and credential relevance. Ordinal rating. \\
\texttt{sem\_financial\_relevance\_final} & integer & 0--4 & Payments, amounts, refunds, and financial obligations. Ordinal rating. \\
\midrule
\multicolumn{4}{@{}l}{\textit{Group E: LLM-assisted persuasion (6)}} \\
\midrule
\texttt{sem\_pp\_authority\_final} & integer & 0/1 & Authority evidenced in the text. \\
\texttt{sem\_pp\_commitment\_consistency\_final} & integer & 0/1 & Commitment and consistency evidenced in the text. \\
\texttt{sem\_pp\_liking\_final} & integer & 0/1 & Liking evidenced in the text. \\
\texttt{sem\_pp\_reciprocity\_final} & integer & 0/1 & Reciprocity evidenced in the text. \\
\texttt{sem\_pp\_scarcity\_final} & integer & 0/1 & Scarcity evidenced in the text. \\
\texttt{sem\_pp\_social\_proof\_final} & integer & 0/1 & Social proof evidenced in the text. \\
\midrule
\multicolumn{4}{@{}l}{\textit{Group E: LLM-assisted emotion and sentiment (5)}} \\
\midrule
\texttt{sem\_et\_anger\_final} & integer & 0/1 & Anger cues evidenced in the text. \\
\texttt{sem\_et\_fear\_final} & integer & 0/1 & Fear cues evidenced in the text. \\
\texttt{sem\_et\_happiness\_final} & integer & 0/1 & Happiness cues evidenced in the text. \\
\texttt{sem\_et\_surprise\_final} & integer & 0/1 & Surprise cues evidenced in the text. \\
\texttt{sem\_sentiment\_final} & string & \texttt{neg}, \texttt{neu}, \texttt{pos} & Overall sentiment of the message. \\
\bottomrule
\end{tabular}
\end{table}

\subsection{Participant table (\texttt{users.csv})}\label{subsec:participant_records}

The file \texttt{users.csv} contains one record for each of the 541 retained participants and 29 columns, with no missing values. \cref{tab:user_features} lists each column together with its type, the values observed in the released data, and its meaning. The column \texttt{user\_id} is a pseudonymous identifier that links each participant to the corresponding evaluations in the response table, and the demographic and Internet-use variables are self-reported and were not independently verified. The \texttt{stp\_}, \texttt{bfi\_}, and \texttt{tei\_} variables are the 20 questionnaire scores computed by the released DVC pipeline from the item-level responses of the source participant table, as described in Table~\ref{tab:questionnaire-scoring}. They are expressed on their instruments' response scales and rounded to seven decimals. The five classification performance measures are proportions computed from each participant's own evaluations and rounded to four decimals; they describe the outcome of the task rather than profiling characteristics and should not be used as predictors of the classifications they are derived from. Since the task is binary, \texttt{phishing\_accuracy} and \texttt{phishing\_recall} coincide for every participant.

\begin{table}[tp]
\centering
\scriptsize
\caption{Variables of \texttt{users.csv}: data type, values observed in the released data, and meaning. The Values column reports observed ranges for demographic variables and the admissible response or score ranges for psychometric and performance variables; these are not necessarily the observed sample minima and maxima. Psychometric scores can take fractional values.}\label{tab:user_features}
\begin{tabular}{@{}p{0.27\linewidth}p{0.10\linewidth}p{0.12\linewidth}p{0.41\linewidth}@{}}
\toprule
\textbf{Variable} & \textbf{Type} & \textbf{Values} & \textbf{Meaning} \\
\midrule
\multicolumn{4}{@{}l}{\textit{Participant identifier (1)}} \\
\midrule
\texttt{user\_id} & integer & 121--2177 & Pseudonymous participant identifier; primary key of the table and foreign key in \texttt{users\_responses\_to\_emails.csv}. \\
\midrule
\multicolumn{4}{@{}l}{\textit{Demographic and Internet-use characteristics (3)}} \\
\midrule
\texttt{age} & integer & 18--78 & Self-reported age in years. \\
\texttt{gender} & string (categorical) & \texttt{Male}, \texttt{Female}, \texttt{Others}, \texttt{Prefer not to say} & Self-reported gender. \\
\texttt{num\_hours\_day\_internet} & integer & 1--24 & Self-reported typical number of hours spent on the Internet per day. \\
\midrule
\multicolumn{4}{@{}l}{\textit{Susceptibility to persuasion, StP-II-B (10)}} \\
\midrule
\texttt{stp\_lack\_of\_premeditation} & float & 1--7 & Tendency to act without thinking ahead. Dimension score. \\
\texttt{stp\_need\_for\_consistency} & float & 1--7 & Need to act consistently with prior statements and behavior. Dimension score. \\
\texttt{stp\_sensation\_seeking} & float & 1--7 & Tendency to seek novel and stimulating experiences. Dimension score. \\
\texttt{stp\_lack\_of\_self\_control} & float & 1--7 & Difficulty in controlling impulses and resisting temptations. Dimension score. \\
\texttt{stp\_social\_influence} & float & 1--7 & Sensitivity to the opinions and behavior of others. Dimension score. \\
\texttt{stp\_need\_for\_avoidance\_of\_similarity} & float & 1--7 & Tendency to avoid resembling others. Dimension score. \\
\texttt{stp\_risk\_preferences} & float & 1--7 & Propensity to accept risk. Dimension score. \\
\texttt{stp\_positive\_attitudes\_towards\_advertising} & float & 1--7 & Favorable attitude towards advertising. Dimension score. \\
\texttt{stp\_need\_for\_cognition} & float & 1--7 & Tendency to engage in and enjoy effortful thinking. Dimension score. \\
\texttt{stp\_need\_for\_uniqueness} & float & 1--7 & Desire to be distinct from others. Dimension score. \\
\midrule
\multicolumn{4}{@{}l}{\textit{Personality traits, BFI-2-XS (5)}} \\
\midrule
\texttt{bfi\_extraversion} & float & 1--5 & Extraversion. Dimension score. \\
\texttt{bfi\_agreeableness} & float & 1--5 & Agreeableness. Dimension score. \\
\texttt{bfi\_conscientiousness} & float & 1--5 & Conscientiousness. Dimension score. \\
\texttt{bfi\_negative\_emotionality} & float & 1--5 & Negative emotionality. Dimension score. \\
\texttt{bfi\_open\_mindedness} & float & 1--5 & Open-mindedness. Dimension score. \\
\midrule
\multicolumn{4}{@{}l}{\textit{Trait emotional intelligence, TEIQue-SF (5)}} \\
\midrule
\texttt{tei\_total\_tei} & float & 1--7 & Global trait emotional intelligence score. \\
\texttt{tei\_well\_being} & float & 1--7 & Well-being factor. Factor score. \\
\texttt{tei\_self\_control} & float & 1--7 & Self-control factor. Factor score. \\
\texttt{tei\_emotionality} & float & 1--7 & Emotionality factor. Factor score. \\
\texttt{tei\_sociability} & float & 1--7 & Sociability factor. Factor score. \\
\midrule
\multicolumn{4}{@{}l}{\textit{Classification performance (5)}} \\
\midrule
\texttt{total\_accuracy} & float & 0--1 & Proportion of the participant's email classifications that match the ground-truth label. \\
\texttt{phishing\_accuracy} & float & 0--1 & Proportion of the phishing emails evaluated by the participant that were classified as phishing. \\
\texttt{genuine\_accuracy} & float & 0--1 & Proportion of the legitimate emails evaluated by the participant that were classified as legitimate. \\
\texttt{phishing\_precision} & float & 0--1 & Proportion of the emails classified as phishing by the participant that were actually phishing. \\
\texttt{phishing\_recall} & float & 0--1 & Proportion of the phishing emails evaluated by the participant that were classified as phishing. \\
\bottomrule
\end{tabular}
\end{table}

\subsection{Participant--email response table (\texttt{users\_responses\_to\_emails.csv})}\label{subsec:response_records}
The file \texttt{users\_responses\_to\_emails.csv} contains one record for each of the 6,479 participant--email evaluations (12 for each of 532 participants, 11 for five and 10 for four, over the 36 emails) and 175 columns. It is a denormalized join of the other two files: five response-level columns, described in \cref{tab:response_features}, are followed by the columns of \texttt{users.csv} (\cref{tab:user_features}) and \texttt{emails.csv} (\crefrange{tab:email_features_1}{tab:email_features_4}), prefixed by \texttt{user\_} and \texttt{stimulus\_}, respectively. The joined columns reproduce the values of the two tables exactly; they are included for convenience, carry no additional information, and can be regenerated by joining on the foreign keys \texttt{user\_id} and \texttt{email\_id}. The identifier \texttt{ID} is unique to each record but not contiguous. The classification \texttt{user\_classification} uses the same coding as \texttt{stimulus\_phishing} (1: phishing; 0: legitimate), so a response is correct when the two values are equal, and \texttt{user\_confidence} ranges from 1 to 7. Participant and stimulus attributes repeat across the rows of the same participant or email and are not independent observations, so analyses should account for clustering by both. Each participant--email pair occurs once: the nine pairs that were recorded more than once in the original export were reduced to their earliest record (13 records removed, see Data cleaning).

\begin{table}[t]
\centering
\small
\caption{Variables of \texttt{users\_responses\_to\_emails.csv}. The glob notation \texttt{user\_*} and \texttt{stimulus\_*} denotes the joined columns, whose names are those of the participant and email tables with the corresponding prefix.}\label{tab:response_features}
\begin{tabular}{@{}p{0.22\linewidth}p{0.09\linewidth}p{0.11\linewidth}p{0.45\linewidth}@{}}
\toprule
\textbf{Variable} & \textbf{Type} & \textbf{Values} & \textbf{Meaning} \\
\midrule
\multicolumn{4}{@{}l}{\textit{Identifiers (3)}} \\
\midrule
\texttt{ID} & integer & 181--13562 & Unique identifier of the response record. \\
\texttt{user\_id} & integer & 121--2177 & Foreign key to the \texttt{user\_id} column of \texttt{users.csv}. \\
\texttt{email\_id} & integer & 1--36 & Foreign key to the \texttt{id} column of \texttt{emails.csv}. \\
\midrule
\multicolumn{4}{@{}l}{\textit{Response variables (2)}} \\
\midrule
\texttt{user\_classification} & integer & 0/1 & Participant's judgment of the email (1: phishing; 0: legitimate). \\
\texttt{user\_confidence} & integer & 1--7 & Participant's confidence in the classification. \\
\midrule
\multicolumn{4}{@{}l}{\textit{Joined attributes (170)}} \\
\midrule
\texttt{user\_*} & as in \cref{tab:user_features} & as in \cref{tab:user_features} & 28 columns: each \texttt{user\_<name>} reproduces the column \texttt{<name>} of \texttt{users.csv} for the participant (all columns except \texttt{user\_id}). \\
\texttt{stimulus\_*} & as in \crefrange{tab:email_features_1}{tab:email_features_4} & as in \crefrange{tab:email_features_1}{tab:email_features_4} & 142 columns: each \texttt{stimulus\_<name>} reproduces the column \texttt{<name>} of \texttt{emails.csv} for the email (all columns except \texttt{id}). \\
\midrule
\textbf{Total} & \textbf{175} & & \\
\bottomrule
\end{tabular}
\end{table}

\section{Technical Validation}\label{sec:technical-validation}

We validated the released files by checking their integrity and by comparing their content with the study design described in the Methods. The checks cover the participant records, the email corpus, the consistency of the archived three-reading LLM proposals for 23 semantic descriptors, and the participant--email responses; they also assess the two supplied reviewer-rating series for 23 semantic descriptors and their adjudicated values. The limitations that users should keep in mind when reusing the data are summarized at the end of the section.

\subsection{Email corpus and features}
The pipeline confirms that the email identifiers are unique, that the table header matches the feature catalog in names and order, and that every counterpart reference is reciprocal. Blank values (70 of 5,148 cells; 1.36\%) are confined to the counterpart identifier of the 12 unpaired emails and to URL-derived fields, mostly for the two emails without web links. The adjudicated semantic records contain constant-zero values for internal-communication cues and anger, whereas the social-proof indicator is positive for one email. These distributions refer to the recorded consensus and were verified against the materialized DVC release.

For the 23 message-text descriptors, the readings of the LLM stage are archived ($36\times23\times3=2{,}484$ judgments). Of the resulting 828 provisional labels, 808 (97.6\%) were unanimous and 20 (2.4\%) had a two-to-one majority; none lacked a majority. As all readings originated from the same assistant in a shared conversational context, these figures describe agreement among recorded readings, not independent inter-rater reliability.

\subsubsection{Inter-annotator agreement for the 23 semantic descriptors}
The supplied review records contain two pre-adjudication ratings and one adjudicated consensus value for each of the $36\times23=828$ email--descriptor combinations. All 828 records passed checks of email--feature uniqueness, descriptor-specific value domains, and alignment of the model proposals with their archived three readings. Agreement between the two recorded reviewer ratings was observed on 802 of 828 pairs (96.86\%), with 26 disagreements. The median of the 23 estimable feature-level Cohen's $\kappa$ coefficients was 0.9444 (interquartile range 0.8421--1.0000), using quadratic weighting for the 12 ordinal descriptors and no weighting for the ten binary descriptors and the three-category sentiment label. No rating pair was excluded as unobservable. The full per-feature results, including observed agreement and disagreement counts, are reported in Supplementary Table~S1. Agreement was not uniform across descriptors: organizational relevance yielded $\kappa=0.4878$, while internal-communication cues and anger each yielded $\kappa=0$ despite observed agreements of 34/36 and 35/36, respectively. The very low prevalence of positive ratings affects the interpretation of the latter two coefficients. The reviewers evaluated the LLM-proposed labels independently before jointly resolving the 26 disagreements; they were not blinded to the proposals. The resulting consensus differed from the model-proposed label in six of the 828 email--descriptor combinations. The agreement statistics therefore quantify consistency of human verification, not agreement between fully blinded annotators.  

\subsection{Participants and responses}\label{subsec:validation_response}
Participant identifiers are unique and each retained participant has response records. The 20 psychometric scores are computed by the pipeline from the item-level responses (Table~\ref{tab:questionnaire-scoring}), which it checks to lie within the response scale of each instrument. The five classification-performance measures are computed by the pipeline from the cleaned response table.

The stratified sampling procedure was largely met. All six topics appear in the set of every participant, and 532 of the 541 participants (98.3\%) evaluated six phishing and six legitimate emails. The other nine have fewer than twelve records because repeated participant--email records were removed: four have ten and five have eleven, with phishing/legitimate compositions of 6/5 (four participants), 5/5 (three), 5/6 (one), and 6/4 (one). For 532 participants, the set contained five easy, five medium, and two hard emails. The number of evaluations per email is uneven, from 30 to 420 (median 144), so email-level statistics are based on samples of different sizes.

The intended difficulty labels are design assumptions, so we compared them with the observed classification accuracy (\cref{tab:difficulty_accuracy}). For phishing emails, accuracy decreases as the intended difficulty increases, from 89.2\% for easy to 76.4\% for medium and 59.2\% for hard emails. For legitimate emails, the intended ordering is not reproduced: easy emails (68.9\%) were classified less accurately than medium ones (83.3\%). Accuracy also varies widely within a level; for instance, it ranges from 30\% to 93\% across the nine easy legitimate emails. The labels should therefore not be treated as a validated difficulty measure for legitimate emails.

\begin{table}[t]
\centering
\small
\caption{Observed classification accuracy by email class and intended difficulty, computed on all 6,479 response records.}\label{tab:difficulty_accuracy}
\begin{tabular}{@{}llrrr@{}}
\toprule
\textbf{Class} & \textbf{Intended difficulty} & \textbf{Emails} & \textbf{Evaluations} & \textbf{Accuracy (\%)} \\
\midrule
Phishing   & Easy   & 6 & 1,082 & 89.2 \\
Phishing   & Medium & 6 & 1,080 & 76.4 \\
Phishing   & Hard   & 6 & 1,080 & 59.2 \\
Legitimate & Easy   & 9 & 1,619 & 68.9 \\
Legitimate & Medium & 9 & 1,618 & 83.3 \\
\bottomrule
\end{tabular}
\end{table}

\subsection{Limitations}\label{subsec:limitations}
The controlled construction of the corpus has inherent limitations. In particular, the stimuli were created as HTML representations of email messages, rather than collected as original EML files from real-world email systems. Consequently, the dataset captures the message content and presentation available to participants, together with features derived from the HTML structure, textual content, and explicitly defined sender information. It does not include additional technical metadata obtainable from original EML messages, such as complete transport headers, email authentication information, or message-routing details. Although such information may provide useful indicators for automated phishing detection, its analysis falls outside the scope of this dataset. The primary objective was instead to provide a controlled collection of email stimuli linked to human classification judgments.

The email features inherit this scope. The deterministic calculations do not inspect real email routing headers, authenticate domains, visit external websites, or infer absent MIME metadata, and button-like elements are identified heuristically on the markup, without rendering the email in a browser. The ARI and URL indicators use the counting, parsing, and substring heuristics documented in Methods and in the feature catalog; these are reproducible measurements of the supplied stimuli rather than independent validations of external destinations. The annotated cue counts refer to cues found in the stimulus as displayed and are not verified against the underlying files or destinations; for instance, an annotated dangerous attachment is not a checked MIME part. Likewise, the annotations characterize evidence in the stimulus, not the actual emotions of users or verified properties of remote services. The archived LLM readings were generated by the same assistant in a shared conversational context, not by independent human annotators or independently trained models; the API-based reannotation workflow included in the code does not reconstruct the original prompts or model settings. The two reviewers independently verified the LLM proposals before discussing disagreements, but both had access to the proposed labels; the resulting agreement should therefore not be interpreted as blinded annotation reliability. Detailed contemporaneous reasons for the 26 reconciled disagreements were not systematically retained, which limits the auditability of individual adjudication decisions. The other 27 cue values were directly coded during corpus preparation, without dedicated computational feature extraction or LLM-assisted annotation. Although many correspond to straightforward observations or counts, some involve qualitative judgments, such as perceived professionalism, contextual relevance, or offer plausibility. They should therefore be interpreted as corpus-preparation annotations rather than independently validated measurements. Neither these directly coded cues nor the four stimulus-design descriptors are included in the 23-descriptor human-agreement statistic.

Finally, the responses should be interpreted within the design of the study. Participants classified simulated emails in an online study, and the dataset records classification judgments and confidence ratings, not observed or self-reported clicking behavior. The intended difficulty labels are design-time assumptions that correspond only partly to the observed performance (see above), the number of evaluations per email is uneven, and nine participants have fewer than twelve records, and therefore not exactly six phishing and six legitimate emails, because repeated records were removed.

\section{Usage Notes}\label{sec:usage-notes}

Analyses should account for within-participant and within-email dependence, for example with crossed random effects or cluster-robust methods where appropriate.
The number of judgments differs among the 36 stimuli, so per-email performance estimates have unequal precision. Intended difficulty is a design-time descriptor, not an independently validated psychometric or behavioral difficulty score, and the legitimate class has no \texttt{hard} stimuli. The five participant classification-performance measures are calculated from these same judgments. They should not be used as explanatory variables when predicting the underlying responses, because this would introduce outcome leakage. The HTML messages represent the study stimuli rather than full \texttt{.eml} messages, and some external image resources may become unavailable.

\section{Data Availability}

The dataset is available on FigShare at \url{https://doi.org/10.6084/m9.figshare.35156965}. \emph{Note that the DOI is currently inactive since the dataset is share privately during peer-review. Please use the following link: \url{https://figshare.com/s/4e89bae44a9a0ac3941a}.}

\section{Code Availability}

The source code for all components is publicly available on GitHub at \url{https://github.com/IVU-Laboratory/Dataset-Phishing-Emails-Human-Classification}. The specific version used to generate the released files is tagged as \texttt{v1.0.0} and carries a Zenodo-assigned DOI and is available at \url{https://doi.org/10.5281/zenodo.24687526}. The dataset used to run the pipeline and the pipeline stages themselves are tracked using DVC, and checkpoints are available through \href{https://dagshub.com/espositoandrea/Dataset-Phishing-Emails-Human-Classification}{DagsHub}.


\section{Author Contributions}
\textbf{Giuseppe Desolda:}
Conceptualization, Funding acquisition, Investigation, Methodology, Project administration, Resources, Software, Supervision, Writing -- Review \& Editing.
\textbf{Andrea Esposito:}
Conceptualization, Methodology, Software, Validation, Visualization, Writing -- Original Draft, Writing -- Review \& Editing.
\textbf{Francesco Greco:}
Conceptualization, Data curation, Investigation, Methodology, Validation, Writing -- Review \& Editing.
\textbf{Cesare Tucci:}
Conceptualization, Methodology, Validation, Writing -- Original Draft, Writing -- Review \& Editing.

\section{Competing Interests}
The authors declare no competing interests.

\section{Funding}
This work has been supported by the Italian Ministry of University and Research (MUR) and by the European Union-NextGenerationEU, under grant PRIN 2022 PNRR ``DAMOCLES: Detection And Mitigation Of Cyber attacks that exploit human vuLnerabilitiES'' (Grant P2022FXP5B) CUP: H53D23008140001. 

\section{Ethics Statement}
The study was reviewed and approved by the Research Ethics Committee of the University of Bari Aldo Moro (reference number: 2025-UNBACLE-0097019|2025-03-26).

\end{document}